\documentclass[aps,prl,reprint,amsmath,amssymb,nofootinbib]{revtex4-2}
\usepackage{amsthm}
\usepackage{tikz}
\usetikzlibrary{arrows.meta}
\definecolor{ink}{HTML}{154461}
\definecolor{active}{HTML}{126867}
\usepackage[hidelinks]{hyperref}
\usepackage{bookmark}
\newcommand{\Ad}{\operatorname{Ad}}
\newcommand{\SCS}{\operatorname{SCS}}
\newcommand{\ket}[1]{\lvert #1\rangle}
\newcommand{\bra}[1]{\langle #1\rvert}
\newcommand{\proj}[1]{\ket{#1}\!\bra{#1}}
\newcommand{\E}{\mathbb E}
\newcommand{\id}{\operatorname{id}}
\newcommand{\miss}{\npreceq}
\newcommand{\eps}{\varepsilon}
\newcommand{\Tr}{\operatorname{Tr}}
\newcommand{\Perm}{\mathfrak S}
\newcommand{\cP}{\mathcal P}
\newcommand{\cW}{\mathcal W}
\newcommand{\cA}{\mathcal A}
\newcommand{\ad}{\mathrm{ad}}
\newcommand{\predraw}{\mathrm{pre}}
\newcommand{\fix}{\mathrm{fix}}
\newcommand{\err}{\operatorname{err}}
\DeclareMathOperator{\SELECT}{SELECT}

\newcommand{\topic}[1]{\par\textit{#1}---\ignorespaces}
\newcounter{result}
\newcommand{\result}[2]{\par\refstepcounter{result}\label{#1}%
  \textit{Theorem \theresult\ (#2)}---\ignorespaces}
\newcounter{proofapp}
\renewcommand{\theproofapp}{\Alph{proofapp}}
\newcommand{\proofapp}[2]{\par\refstepcounter{proofapp}\label{#1}%
  \pdfbookmark[1]{Appendix \theproofapp. #2}{outline.#1}%
  \setcounter{equation}{0}\textit{Appendix \theproofapp: #2}---\ignorespaces}

\hypersetup{
  pdftitle={The Query Cost of Coherently Ordering Quantum Gates},
  pdfauthor={Wael Drif},
  pdfsubject={Quantum query complexity and coherent control of gate order},
  bookmarksnumbered=true,bookmarksopen=true,bookmarksopenlevel=0
}

\newtheoremstyle{supplement}{8pt}{8pt}{\normalfont}{}{\bfseries}{.}{.55em}{}
\theoremstyle{supplement}
\newtheorem{lemma}{Lemma}[section]
\newtheorem{proposition}[lemma]{Proposition}
\newtheorem{corollary}[lemma]{Corollary}
\newcommand{\smparagraph}[1]{\par\addvspace{.7\baselineskip}%
  \noindent\textbf{#1}\quad\ignorespaces}
\newcommand{\smitem}[2]{%
  \noindent\hyperref[#1]{\textcolor{ink}{\makebox[2.9em][l]{\bfseries\ref*{#1}}#2}}%
  \nobreak\dotfill\makebox[1.6em][r]{\pageref{#1}}\par}

\begin{document}

\title{The Query Cost of Coherently Ordering Quantum Gates}
\author{Wael Drif}
\email[Contact author: ]{wael.drif@keio.jp}
\affiliation{Graduate School of Science and Technology, Keio University,
3-14-1 Hiyoshi, Kohoku, Yokohama, Kanagawa 223-8522, Japan}

\bookmarksetup{depth=-1}
\begin{abstract}
How many calls are needed to order unknown unitaries coherently?
With classical gate choices in sufficiently large dimension, the shortest schedule containing every order as a subsequence is optimal for exact simulation.
Fix the orders and budget. Let \(q\) be the best coverage probability a random schedule can guarantee for each order.
As the dimension grows, the optimal half-diamond error tends to \(1-q^2\) for schedules drawn in advance and \(1-q\) with feedback.
For all permutations of \(n\) gates at fixed error \(0<\varepsilon<1\), randomization halves the leading cost from \(n^2\) to \(n^2/2\).
\end{abstract}
\maketitle
\bookmarksetup{depth=3}
\bookmark[page=1,level=0,view=Fit]{Letter}

A quantum switch lets two orders of the same operations interfere~\cite{chiribella}.
For unknown unitaries \(A\) and \(B\), a control qubit in the state \(\ket{+}=(\ket0+\ket1)/\sqrt2\)
and a target in the state \(\ket{\psi}\) give the output
\[
  \frac{\ket0\,BA\ket{\psi}+\ket1\,AB\ket{\psi}}{\sqrt2}.
\]
Measuring the control in the order basis first would erase the interference.
A circuit can preserve it by calling \(A,B,A\) in that order and coherently choosing which call to \(A\) acts on the target.
The other call acts on an auxiliary system that ends in the same state in both branches.

For \(n\) gates the same idea raises a scheduling question. How short can a sequence of calls be while accommodating every requested order?
Colnaghi et al.~\cite{colnaghi} gave a quadratic construction for all permutations.
Facchini and Perdrix~\cite{facchini} related the cost to the shortest sequence containing every order as a subsequence.
They proved a lower bound for circuits that can only rewire registers between calls and conjectured that it holds for general circuits.
Ara\'ujo, Costa, and Brukner~\cite{araujo} also invoked this subsequence condition.
The task here is to reproduce the entire controlled operation.
Deciding a property of the gates under a promise can require less information~\cite{renner,escandon}.

More recently, Mothe and Bavaresco~\cite{mothe} gave quadratic simulations for broader classes of circuits with classical or quantum control of order~\cite{wechs}.
They asked whether this cost is unavoidable in the worst case.

The difficulty is to show that every circuit faces this scheduling constraint.
The impossibility of switching two unknown gates with one call to each~\cite{chiribella} leaves open what repeated calls can achieve.
A circuit might store information about a gate for later use, or learn enough about the order to change its schedule.
We show that neither strategy lowers the exact cost in sufficiently large dimension.
The reason is that a missed order can hide the correct target state, while exact coherence prevents the circuit's measurement record from revealing which order was requested.

Allowing error changes both constraints.
A single measurement can identify a group of orders that fit in a short schedule while preserving their mutual coherence.
We obtain the optimal worst-case error in the limit of large target dimension, both when the circuit can use such a measurement to choose its calls and when it draws a schedule in advance.
For all permutations, either strategy halves the leading cost at any fixed positive error below one.
The exact lower bound also settles the worst-case scaling conjectured in Ref.~\cite{mothe} when the dimension can grow with \(n\).

\pdfbookmark[1]{Gate calls and exact synthesis}{topic1}
\topic{From gate calls to words}
Write \([j]=\{1,\ldots,j\}\) for any positive integer \(j\). Let \(\cP=(\pi_1,\ldots,\pi_k)\) be a known nonempty family of distinct permutations of \([n]\).
The entry \(\pi_r(j)\) is the \(j\)th gate in order \(r\).
Label \(i\) supplies an unknown unitary \(U_i\) on a target \(T\simeq\mathbb C^d\).
The tuple \(U=(U_1,\ldots,U_n)\) is arbitrary.
On the control \(C\simeq\mathbb C^k\) and target we seek the channel \(\cW_U(\rho)=W(U)\rho W(U)^\dagger\), where
\begin{equation}\label{eq:W}
 W(U)=\sum_{r=1}^k\proj r_C\otimes U_{\pi_r(n)}\cdots U_{\pi_r(1)} .
\end{equation}
Each branch uses each label once, so changing individual gate phases gives only a common phase.
Here \(\ket r_C\) labels the requested order and \(\rho\) is a density operator. A channel is a completely positive, trace-preserving linear map.
The simulation must work on every input, including inputs entangled with an external reference.

One call invokes a single gate label on a \(d\)-dimensional register.
The \emph{word} \(w\) lists the labels in time order.
The budget \(m\) bounds its length \(|w|\) on every run, including calls on auxiliary registers.
Parallel calls count separately and can be serialized.
Between calls the circuit may use arbitrary quantum memory, operations and measurements that are independent of \(U\) except through previous calls.
A \emph{fixed} circuit always uses one word.
A \emph{preselected} circuit draws its entire word before receiving the input, independently of the input and gates.
A \emph{classically adaptive} circuit may choose the next label or stop according to recorded outcomes.
All three may use measurement results in the intervening operations.

The constructions need only forward calls.
For the lower bounds we also allow \(U_i^\dagger\) and local control, which lets a qubit enable or disable the chosen gate.
Even a disabled call counts.
Such control is an extra resource~\cite{control}.
The label \(i\) is always chosen classically.

A word \(w\) \emph{covers} \(\pi\), written \(\pi\preceq w\), if deleting zero or more letters from \(w\) leaves \(\pi\).

The shortest common supersequence length is
\begin{equation}\label{eq:S}
 S=\SCS(\cP)=\min\{|w|:\pi_r\preceq w\ \text{for all }r\in[k]\}.
\end{equation}

\begin{figure}[t]
\centering
\begin{tikzpicture}[x=1cm,y=1cm,font=\footnotesize,
 box/.style={draw=ink,fill=ink!8,rounded corners=1pt,
 minimum width=4.5mm,minimum height=3.6mm,inner sep=0pt},
 dot/.style={circle,fill=black!60,inner sep=1.35pt}]
\node[anchor=west,font=\footnotesize\bfseries] at (-.10,.99) {(a) Five calls};
\node[anchor=west,font=\footnotesize\bfseries] at (4.23,.99) {(b) Four calls};
\draw[black!30] (4.06,1.15)--(4.06,-1.39);
\node[anchor=west] at (-.10,.51) {Order};
\foreach \i/\j in {1/1,2/2,3/3,4/1,5/2}
 \node at (.84+.56*\i,.51) {\(\j\)};
\foreach \i/\w in {1/1231,2/2312,3/3123}
 \node at (4.83+.94*\i,.51) {\(\w\)};
\node[anchor=west] at (4.23,.51) {Order};
\foreach \r/\ord in {1/123,2/231,3/312}{
 \pgfmathsetmacro{\yy}{.38-.51*\r}
 \node at (.33,\yy) {\(\ord\)};
 \draw[black!45] (1.06,\yy)--(3.94,\yy);
 \foreach \i/\j in {1/1,2/2,3/3,4/1,5/2}{
  \pgfmathtruncatemacro{\take}{(\i>=\r)&&(\i<\r+3)}
  \ifnum\take=1 \node[box] at (.84+.56*\i,\yy) {\(\j\)};
  \else \node[dot] at (.84+.56*\i,\yy) {};\fi}
 \node at (4.64,\yy) {\(\ord\)};
 \foreach \i in {1,2,3}{
  \pgfmathtruncatemacro{\offsetrow}{mod(\r-\i+3,3)}
  \ifnum\offsetrow<2
    \node[box,draw=active,fill=active!8,text=active] at (4.83+.94*\i,\yy) {\(\checkmark\)};
  \else \node at (4.83+.94*\i,\yy) {---};\fi}}
\end{tikzpicture}
\caption{Three cyclic orders. (a) Each row follows one branch of the same coherent computation. Boxes mark calls on the target and dots mark calls on auxiliary registers. (b) A check marks an order covered by the word above it. Each word shown covers two orders.}
\label{fig:routing}
\end{figure}
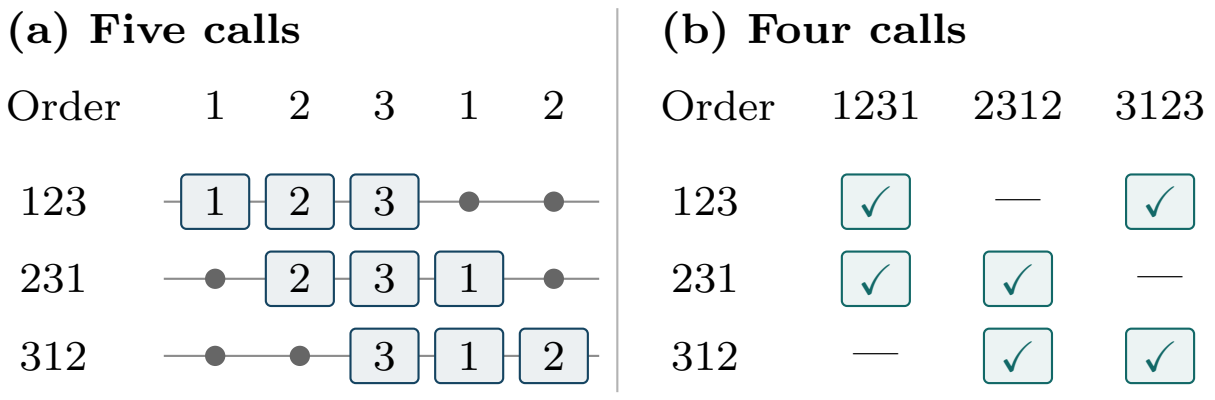

\result{thm:exact}{exact synthesis}
A fixed word of length \(S\) suffices in every dimension.
For fixed and preselected schedules, \(S\) is optimal if \(d>(2S-1)^2\).
For classically adaptive schedules it is optimal if \(d>k(2S-1)^2\).

The five slots in Fig.~\ref{fig:routing}(a) suffice for all three cyclic orders because the circuit can route the target through a different triple in each branch.
A dedicated auxiliary register for each label keeps the unused calls from revealing the order.
For the converse we test the circuit on gates that permute basis states at random.
Even if the circuit calls a gate early and stores the result, it is unlikely to know the input that will reach that gate later.
Appendixes~\ref{app:routing}--\ref{app:converse} turn this observation into a bound on every circuit.

\pdfbookmark[1]{Optimal error and fractional coverage}{topic2}
\topic{How much coherence can a short schedule preserve?}
Below \(S\), every word misses an order.
Figure~\ref{fig:routing}(b) suggests varying which order is missed.
This raises a physical question. How much can the circuit learn about the requested order without destroying the interference it needs to reproduce?
Let \(\cA_m\) be the set of words of length at most \(m\) and \(\Delta(X)\) the distributions on a finite set \(X\).
Define the \emph{fractional coverage}
\begin{equation}\label{eq:q}
 q_m=\max_{\nu\in\Delta(\cA_m)}\min_{r\in[k]}
      \Pr_{w\sim\nu}\{\pi_r\preceq w\}.
\end{equation}
It is the largest probability of coverage we can guarantee for each order.
We have \(q_m=1\) exactly when \(m\ge S\).

We measure error by the largest trace distance between actual and ideal outputs.
Let \(\mathcal E_U\) be the channel implemented by a simulator \(\mathcal E\), averaged over its outcomes and random choices.
Its worst-case half-diamond distance is
\begin{equation}\label{eq:error}
 \err(\mathcal E)=\sup_{U,\rho}\tfrac12
 \|(\id_R\otimes(\mathcal E_U-\cW_U))(\rho)\|_1 .
\end{equation}
The state \(\rho\) ranges over the control, target, and an untouched reference \(R\) of dimension \(kd\).
Here \(\id_R\) is the identity channel and \(\|X\|_1=\Tr\sqrt{X^\dagger X}\).
Write \(e_m^{\ad}(d)\), \(e_m^{\predraw}(d)\) and \(e_m^{\fix}(d)\) for the infimum errors at budget \(m\) with adaptive, preselected, and fixed schedules, respectively.

\result{thm:frac}{error at a fixed budget}
Put \(q=q_m\), \(\eta=(2m+1)/\sqrt d\), and \([x]_+=\max\{0,x\}\).
For every family and dimension,
\begin{align}
 [1-(\sqrt q+\eta)^2]_+ &\le e_m^{\ad}(d)  \le 1-q ,\label{eq:ad}\\
 [1-(q+\eta)^2]_+       &\le e_m^{\predraw}(d) \le 1-q^2 .\label{eq:pre}
\end{align}
For \(m<S\), \(e_m^{\fix}(d)\ge[1-\eta^2]_+\).
At fixed family and budget the upper bounds in Eqs.~\eqref{eq:ad} and~\eqref{eq:pre} are the respective limits as \(d\to\infty\).

\pdfbookmark[1]{Choosing the schedule by measurement}{topic3}
\topic{Choosing the schedule by measurement}
When \(q>0\), group the orders into possibly overlapping subsets, each covered by a word.
Choose probabilities for the groups so that every order belongs to a sampled group with probability \(q\) (Appendix~\ref{app:routing}).
For group \(a\) let \(\lambda_a\) be its probability, \(w_a\) its word and \(P_a\) the projector onto its control states, acting trivially on \(T\).
Then \(\sum_a\lambda_a P_a=qI\).
The adaptive circuit measures the control with operators
\begin{equation}\label{eq:instrument}
 K_a=\sqrt{\lambda_a/q}\,P_a
 \quad\text{and uses }w_a\text{ on outcome }a .
\end{equation}
On a state \(\rho\) of \(CT\), the probability of \(a\) is \(\Tr(K_a\rho K_a^\dagger)\).
The measurement preserves relative amplitudes within the group.
A preselected circuit can instead draw \(a\) first and test membership in that group. If the test fails, it still has to use the chosen word.

For the rotations in Fig.~\ref{fig:routing}, no four-call word covers all three orders.
Choosing a column in panel (b) uniformly gives \(q_4=2/3\).
The three measurement operators are the two-order projectors divided by \(\sqrt2\).
An outcome rules out one order without distinguishing the other two.
The limiting errors are \(1/3\) with adaptation and \(5/9\) with preselection.

The advantage persists at finite dimension.
For the orders \(12\) and \(21\), two calls give \(q_2=1/2\).
On a ten-qubit target (\(d=1024\)), Theorem~\ref{thm:frac} gives
\begin{equation*}
 e_2^{\ad}\le\tfrac12,\qquad
 e_2^{\predraw}\ge\tfrac{583}{1024},\qquad
 e_2^{\fix}\ge\tfrac{999}{1024}.
\end{equation*}
Here a measurement in the order basis already beats every input-independent choice of schedule.

\pdfbookmark[1]{The limit on coherence}{topic4}
\topic{The limit on coherence}
A verifier can keep a coherent copy of the order label in a reference and test the entire superposition of correct outputs.
The verifier chooses the input weights (squared amplitudes) so that every word covers at most weight \(q\), as guaranteed by the minimax theorem.
For each word, the ideal output thus has weight at most \(q\) on the covered labels.
With preselection, learning the word leaves the input weights unchanged.
At most a fraction \(q\) of the input can then contribute through covered labels, giving the second factor of \(q\).

To control the missed orders, choose independent uniform permutations of the basis states as gates.
Each order traces a path from a known state to a hidden endpoint.
An early call has little chance of finding the hidden input on which a later step depends.
Drawing on permutation chains~\cite{chia}, Appendix~\ref{app:path} bounds this effect by changing at most two entries of a permutation.
The same gate distribution works for every order, so the correction \(\eta\) is independent of \(k\) (Appendix~\ref{app:converse}).

\pdfbookmark[1]{Permutation thresholds}{topic5}
\topic{Why a fixed error halves the leading cost}
Consider the family \(\Perm_n\) of all \(n!\) permutations.
The exact cost in Theorem~\ref{thm:exact} depends on a word that covers every order.
Classical bounds~\cite{kleitman,tan} give
\begin{equation}\label{eq:exactasym}
 \SCS(\Perm_n)=(1-o(1))n^2 .
\end{equation}
For fixed or preselected schedules, \(d\ge4n^4\) suffices for this exact cost.
This establishes the large-dimension form of the Facchini--Perdrix conjecture~\cite{facchini} for arbitrary intervening operations.
The sufficient dimension in Theorem~\ref{thm:exact} for exact adaptive synthesis still depends on \(k=n!\).

For approximation, symmetry makes \(q_m\) the largest \emph{fraction} of permutations covered by a single word.
To see why half the exact budget is special, consider repeated sweeps through a random ordering of the labels.
Within a sweep the target can follow any increasing run.
Each drop in the requested order, measured in the chosen ordering, forces a new sweep.
For example, \(2,4,1,3\) has one drop in the natural ordering and needs two sweeps.
A typical permutation has about \(n/2\) drops.
Conversely, Hunter's coverage theorem~\cite{hunter} implies that a word a fixed fraction below \(n^2/2\) covers only an exponentially small fraction of all permutations.

\result{thm:sharp}{all permutations and small families}
Fix \(0<\eps<1\).
For either adaptive or preselected schedules let \(Q_\eps(n,d)\) be the minimum budget for \(\Perm_n\) at error at most \(\eps\).
Uniformly for \(d\ge16n^4/(1-\eps)\),
\begin{equation}\label{eq:window}
 Q_\eps(n,d)=\bigl(\tfrac12+o(1)\bigr)n^2
 \quad (n\to\infty).
\end{equation}
At the same error and dimensions a fixed schedule still needs exactly \(\SCS(\Perm_n)\) calls.
Moreover, for each fixed \(0<c<1/2\) and all sufficiently large \(n\), some family of \(O_{c,\eps}(n)\) orders requires more than \(cn^2\) calls even with adaptation.

The linear size of the family is optimal up to a constant factor.
To obtain it, we group consecutive calls into blocks and ignore their internal order when counting covered permutations.
Even this relaxed rule admits very few permutations in a short schedule.
There are far fewer lists of blocks than words, so a small sample of orders suffices to test every schedule at once (Appendix~\ref{app:full}).
The \hyperref[sm:start]{Supplemental Material} gives a quantitative bound on the transition near \(n^2/2\) (Sec.~\ref{sm:app:full}) and treats heralded success, unequal costs, and repeated labels (Sec.~\ref{sm:app:other}).

\pdfbookmark[1]{Worst-case fixed-order simulation}{topic6}
\topic{What does it cost to fix the order of a circuit?}
A circuit with \(n\) open slots takes \(n\) channels as arguments, uses each once, and produces a channel from a global input to a global output.
Such a transformation is called a superchannel.
Classical control of order uses a quantum instrument at each step. This measurement produces a quantum output and a classical outcome naming the next unused label.
With quantum control of order the circuit can also maintain coherence between different choices~\cite{wechs,mothe}.
A fixed-order simulator may call each argument repeatedly, but its word must be the same for every global input.

\topic{Corollary (worst-case simulation)}
Consider deterministic exact simulation by a fixed-order circuit as in Definition 1 of Ref.~\cite{mothe}.
For each circuit to be simulated, minimize the number of physical calls and then take the worst case over circuits.
Let \(M_{\rm C}\) denote this cost for classical control on arbitrary channels and \(M_{\rm Q}\) for quantum control on unitary channels, the two settings of Theorems 1 and 2 of Ref.~\cite{mothe}.
For \(n\) slots of input and output dimension \(d\), with unrestricted finite global systems and \(d\ge4n^4\),
\begin{equation}\label{eq:mb}
 M_{\rm C}=\SCS(\Perm_n)\le M_{\rm Q}\le n^2 .
\end{equation}
Thus both costs are \((1+o(1))n^2\).
The key example is a single circuit that measures an input register to learn which permutation to apply.
One simulator must use the same word for every input permutation (Appendix~\ref{app:mb} and Sec.~\ref{sm:app:classes}).

\pdfbookmark[1]{Discussion}{topic7}
\topic{Discussion}
The small families isolate the cost of classical gate choices. A device that accepts a coherent label and applies
\[
 \SELECT(U)=\sum_{i=1}^n\proj i\otimes U_i
\]
permits exact synthesis of Eq.~\eqref{eq:W} in \(n\) calls.
At step \(j\) the label can be computed from the order register and erased after the call.
For the hard families in Theorem~\ref{thm:sharp}, take \(d=\lceil16n^4/(1-\eps)\rceil\).
The quadratic separation then needs only \(O(\log n)\) control and target qubits. Workspace is unrestricted.

For noisy gates the environment can reveal which call acted on the target.
The scheduling laws survive if each gate supplies the same isometry on every call and returns its environment (Sec.~\ref{sm:app:channel}).
When the environment is lost, two distinct orders already contain a two-channel switch. Keep a pair whose relative order changes and set all other channels to the identity.
For arbitrary channels, work on lower bounds~\cite{bavaresco,goldin} led to proofs that no finite exact simulation exists for \(d\ge2\)~\cite{li,cheng}.
At fixed \(0<\eps<1/2\) the cost grows quadratically in \(d\)~\cite{cheng}.

For unitaries, varying the schedule gives the leading saving. One initial measurement attains the optimal limiting error.
The asymptotic cost for single-qubit gates remains open. Does polynomial dimension already force the full exact adaptive cost for all permutations?

\begin{samepage}
\bookmarksetup{depth=0}
\begin{acknowledgments}
\bookmarksetup{depth=3}
\leavevmode\pdfbookmark[1]{Acknowledgments}{thanks}%
I thank Caisheng Cheng for helpful discussions and comments on the manuscript.
\end{acknowledgments}

\pdfbookmark[1]{AI use disclosure}{disclosure}
\topic{AI Use Disclosure}
I used OpenAI ChatGPT/Codex (GPT-6.3 mainly) for derivations, calculations, proof checks, literature review, writing, and typesetting.
I directed the analysis and checked the original derivations against the stated methods.\par
\end{samepage}

\onecolumngrid
\clearpage
\twocolumngrid
\pdfbookmark[0]{End Matter}{endmatter}
\begin{center}\textbf{End Matter}\end{center}
\renewcommand{\theequation}{\theproofapp\arabic{equation}}
\renewcommand{\theHequation}{\theproofapp.\arabic{equation}}

\proofapp{app:routing}{Routing and error upper bounds}
For each covered order choose a subsequence of the word spelling that order.
Initialize one \(d\)-dimensional auxiliary \(D_i\) per label in \(\ket0\).
In that branch, swap the target with \(D_i\) before and after each unselected call to label \(i\).
These swaps depend coherently on the control.
If \(i\) occurs \(m_i\) times, \(D_i\) ends in \(U_i^{m_i-1}\ket0\) on every covered branch.
Thus discarding the auxiliaries preserves the full operation on the covered subspace.

For \(q>0\), draw a word from an optimizing distribution in Eq.~\eqref{eq:q}.
If order \(r\) has coverage probability \(c_r\), independently retain it when covered with probability \(q/c_r\).
The resulting distribution on word-subset pairs gives the \(\lambda_a,P_a\) above.
Since \(\sum_a\lambda_a P_a=qI\), Eq.~\eqref{eq:instrument} is a complete measurement.

Write a channel in Kraus form, \(\rho\mapsto\sum_jL_j\rho L_j^\dagger\), where \(\sum_j L_j^\dagger L_j=I\).
If a unit row of coefficients combines them to \(\sqrt{s}W(U)\), complete that row to a unitary.
Mixing the operators by this unitary leaves the channel unchanged and exhibits \(\cW_U\) with weight \(s\) in a convex decomposition.
Indeed, the remaining operators satisfy \(\sum_{j>1}L_j^{\prime\dagger}L'_j=(1-s)I\) after mixing. The error is at most \(1-s\) since two states have trace distance at most one.

For adaptation the operators are \(W(U)K_a\).
Combining them with coefficients \(\sqrt{\lambda_a}\) gives \(\sqrt q W(U)\).
For preselection, draw \(a\) with probability \(\lambda_a\), measure \(\{P_a,I-P_a\}\), and route on the first outcome.
On the second, expend the same calls on auxiliaries.
The first outcomes have operators \(\sqrt{\lambda_a}W(U)P_a\).
The same row, extended by zeros, gives \(qW(U)\).
For \(q=0\) both upper bounds are trivial.

\proofapp{app:path}{Endpoint of a missed order}
Let the gates be independent uniform permutations of \([d]\) acting on the computational basis.
For order \(\pi=\pi_r\), fix \(x_0\) and write \(x_j=U_{\pi(j)}(x_{j-1})\).
On input \(\ket r\ket{x_0}\), let \(Y\) be the output target measured in this basis.
We claim
\begin{equation}\label{eq:path}
 \E_U\Pr\{\pi\miss w,\ Y=x_n\mid U\}\le\eta^2 .
\end{equation}

Independently sample \(n\) uniform points \(x_1,\ldots,x_n\) of \([d]\) and \(n\) uniform base permutations \(B_1,\ldots,B_n\).
For \(i=\pi(j)\) put \(U_i=\tau_{B_i(x_{j-1}),x_j}B_i\), where \(\tau_{a,b}\) exchanges \(a,b\) and \(\tau_{a,a}=I\).
Conditional on the path this is uniform subject to the specified transition, since every allowed permutation has \(d\) preimages.
Each gate tuple determines its path, so its probability is \(d^{-n}((d-1)!)^{-n}=(d!)^{-n}\).

Purify the circuit, keeping private orthogonal copies of all classical choices and padding stopped histories with identities.
Let \(t\) be the length of the prefix of \(\pi\) matched greedily before a call. The count advances precisely on a call to \(\pi(t+1)\) when \(t<n\). Taking the first possible match always leaves the longest suffix, so a word misses \(\pi\) exactly when it ends with \(t<n\).
In a comparison circuit use \(B_i\) in place of \(U_i\) whenever \(j>t+1\).
At fixed \(B\) the unnormalized vector in each history depends only on \(x_0,\ldots,x_t\) before that call.
Indeed the only retained query that can expose another point has \(j=t+1\), which advances the prefix.

For each sector requiring a replacement, average at fixed \(B\) and prefix, without conditioning on observing the sector.
The two exchanged points \(a,b\) are independent uniform.
For \(\ket s=d^{-1/2}\sum_x\ket x\), use \(\tau_{a,b}-I=-(\ket a-\ket b)(\bra a-\bra b)\) to obtain
\begin{equation}\label{eq:swap}
 \E[(\tau_{a,b}-I)^\dagger(\tau_{a,b}-I)]
 =\tfrac4d(I-\proj s).
\end{equation}
The forward difference is \((\tau_{a,b}-I)B_i\), the inverse difference \(B_i^\dagger(\tau_{a,b}-I)\).
Thus the mean squared change is at most \(4/d\) times the squared sector norm, also with local control.
Summing over the orthogonal sectors just after label selection bounds the root mean square change by \(2/\sqrt d\) per step.

Telescope between circuits with a comparison prefix and a real suffix. At each replacement the two suffixes coincide and are isometries.
The final vectors differ by at most \(2m/\sqrt d\) in root mean square.
In every missed comparison history \(t<n\), so \(x_n\) is still uniform and independent of that sector's vector.
Projecting onto the event in Eq.~\eqref{eq:path} therefore gives root mean square norm at most \(1/\sqrt d\) there.
The triangle inequality proves the claim.

\proofapp{app:converse}{Exact and approximate converses}
For a fixed word missing \(r\), Eq.~\eqref{eq:path} forces error at least \(1-\eta^2\).
In an exact circuit at fixed \(U\), each word defines a completely positive subchannel proportional to \(\cW_U\).
Indeed, applying the subchannels to half a maximally entangled state gives positive operators summing to a rank-one projector.
Each must be a multiple of it, and the blocks of the resulting matrix give the map on all matrix units up to a common normalization.
Thus the word law is independent of the input.
For preselection it is also independent of \(U\). Each word of positive probability must therefore work exactly for every \(U\).
At \(m=S-1\), each word misses an order, so \(d>(2S-1)^2\) rules out fixed and preselected exact simulation.
For adaptation at that budget, every word misses at least one order.
Sum Eq.~\eqref{eq:path} over all \(r\), using exactness and the common word law for each \(U\), to obtain \(1\le k\eta^2\).
This proves Theorem~\ref{thm:exact}.

For approximate simulation, finite minimax applied to the coverage indicators gives
\begin{equation}\label{eq:dual}
 q=\min_{p\in\Delta([k])}\max_{w\in\cA_m}b_w,\qquad
 b_w=\sum_{r:\pi_r\preceq w}p_r .
\end{equation}
Fix a minimizing \(p\).
Write \(y_r\) for the endpoint in order \(r\).
Use the input \(\sum_r\sqrt{p_r}\ket r_R\ket r_C\ket{x_0}_T\) and project onto the ideal output
\[
 \ket\Psi=\sum_r\sqrt{p_r}\ket r_R\ket r_C\ket{y_r}_T .
\]
The reference keeps the tested inputs distinct even if endpoints coincide.
Split the purified output according to whether the word covers the reference label.
The private record is left untouched by the projection.
On the covered part in word sector \(w\), contraction with \(\bra\Psi\) has norm \(\sqrt{b_w}\).
Orthogonality of the sectors bounds the resulting squared norm by \(q\).
For preselection let \(\nu_w\) be the probability of word \(w\) on each basis input. The covered part itself has squared norm \(\nu_w b_w\) in that sector, giving the stronger bound \(\sum_w\nu_w b_w^2\le q^2\).

On the missed part first project onto \(T=y_r\) controlled by \(R\), which leaves the contraction unchanged.
By Eq.~\eqref{eq:path} its mean squared norm is at most \(\sum_r p_r\eta^2=\eta^2\).
Thus mean acceptance is at most \((\sqrt q+\eta)^2\) or \((q+\eta)^2\), respectively, by the triangle inequality in root mean square.
The ideal output always passes, so the rejection probability lower bounds the error. This proves Theorem~\ref{thm:frac}.

\proofapp{app:full}{Permutation thresholds}
For \(\Perm_n\), uniform weights in Eq.~\eqref{eq:dual} bound \(q_m\) above by the largest covered fraction. Uniformly relabeling a maximizing word attains that fraction for each order.
A random sweep order makes the requested ranks a uniform permutation.
Its descent count has mean \((n-1)/2\) and variance \(O(n)\), since comparisons at disjoint positions are independent.
Thus \(n/2+O_\eps(\sqrt n)\) sweeps suffice by Chebyshev's inequality, taking the miss probability below \(\eps/2\).

Fix \(0<c<1/2\) and \(m=\lfloor cn^2\rfloor\).
Let \(\gamma=1/2-c\), \(B=\lfloor\gamma n/4\rfloor\), and \(L=\lceil m/B\rceil\).
For large \(n\), partition any length-\(m\) word into \(L\) blocks of length at most \(B\). Shorter words may be padded.
Keep each block's set of labels and allow them in any order.
A permutation fits if its letters can each be assigned to a block containing that letter, with nondecreasing block indices.
For a uniform permutation match greedily from the current block, starting at block one.
Rank all labels at each block by their next occurrence including that block, breaking ties by label and putting absent labels last.
Let \(X_j\) be the rank of the next letter from the current block, staying put after failure.
On success, each rank is at most \(B\) times the number of blocks scanned inclusively, so
\(\sum_j X_j\le B(L-1+n)\).

With \(h=n-j+1\) letters left, their mean rank at any fixed block is the mean of a uniform sample without replacement from \([n]\).
For \(u>0\), except with probability at most \(nLe^{-u}\), every such mean is at least \((n+1)/2-n\sqrt{u/(2h)}\) by Hoeffding's inequality~\cite{hoeffding}.
This covers the history-dependent current block, where that mean is the conditional expectation of \(X_j\).
Call this conditional expectation \(\mu_j\) and set \(z=n^{3/2}\sqrt{u/2}\).
Since \(\sum_{h=1}^nh^{-1/2}\le2\sqrt n\), outside the exceptional event \(\sum_j\mu_j\ge n(n+1)/2-2z\).
Each \(X_j-\mu_j\) has conditional mean zero and conditional range of length at most \(n\).
Iterating Hoeffding's exponential moment bound gives \(\E e^{-\lambda\sum_j(X_j-\mu_j)}\le e^{\lambda^2n^3/8}\).
Taking \(\lambda=4z/n^3\) bounds the probability of a drop by at least \(z\) by \(e^{-u}\).
Thus
\begin{equation}\label{eq:tail}
 \Pr\left\{\sum_j X_j\le \tfrac{n(n+1)}2-3z\right\}
 \le(nL+1)e^{-u}.
\end{equation}
Take \(u=\gamma^2n/32\). Then \(3z=3\gamma n^2/8\) and \(B(L-1+n)\le(1/2-3\gamma/4)n^2\).
Hence the fitting probability is at most \(e^{-\alpha n}\) for some \(\alpha>0\) and large \(n\).

Set \(\beta=(1-\eps)/4\).
For \(k=\lceil An\rceil\) independent uniform orders, the probability some block list fits at least \(\beta k\) is at most \(2^{nL+k}e^{-\alpha n\beta k}=o(1)\) for large constant \(A\), since \(L=O_c(n)\).
Duplicates have probability at most \(\binom k2/n!\).
Thus \(q_m\le\beta\) for some such family and also for all permutations.
Now \(\eta\le\sqrt{1-\eps}/4\) for large \(n\), so \((\sqrt{q_m}+\eta)^2\le9(1-\eps)/16\).
Theorem~\ref{thm:frac} rules out error \(\eps\).
As \(c\) can approach \(1/2\), this proves the lower bound in Eq.~\eqref{eq:window}.
Concatenation costs \(kn\), proving size optimality.
For fixed words shorter than \(S\le n^2\), \(\eta^2\le(1-\eps)/4\).
This proves Theorem~\ref{thm:sharp}.

\proofapp{app:mb}{Worst-case simulation}
We address the conjecture in Appendix E.2 of Ref.~\cite{mothe}. Set \(S=\SCS(\Perm_n)\) and count every call, including any returned for reuse.
A single circuit measures the permutation register of its global input in the order basis, stores the answer, and sends the target through the indicated channels.
This is a valid classical choice at every step under Definition 5 and hence is also allowed under Definition 6.
Restrict both tasks to unitary arguments and basis inputs.
Any fixed-order simulator (Definition 4) has one word independent of that input.
If it misses an order, Eq.~\eqref{eq:path} contradicts exactness for \(m<S\) since \(d\ge4n^4\).

Conversely, run the initial instrument of any classically controlled circuit. Scan a shortest common word, using each skipped slot on a fresh input and discarding its output.
Execute the requested channel at its first available occurrence, then run the prescribed instrument to obtain the next label, or the final operation after the last match.
Skipped calls leave the simulated state unchanged, so the instrument statistics and conditional states agree at each step.
Every prefix extends to a permutation. Matching it greedily leaves the longest possible suffix, so the scan succeeds regardless of later choices. Thus \(M_{\rm C}=S\).
The quantum upper bound is Theorem 2 of Ref.~\cite{mothe}.
\clearpage
\onecolumngrid
\raggedbottom
\fontsize{10.95}{13.5}\selectfont
\setcounter{secnumdepth}{2}
\setcounter{section}{0}
\setcounter{figure}{0}
\setcounter{equation}{0}
\renewcommand{\thesection}{S\arabic{section}}
\renewcommand{\thesubsection}{\thesection.\arabic{subsection}}
\makeatletter
\let\p@subsection\@empty
\makeatother
\renewcommand{\thefigure}{S\arabic{figure}}
\renewcommand{\theequation}{S\arabic{equation}}
\renewcommand{\theHsection}{supp.\arabic{section}}
\renewcommand{\theHsubsection}{\theHsection.\arabic{subsection}}
\renewcommand{\theHfigure}{supp.\arabic{figure}}
\renewcommand{\theHequation}{supp.\arabic{equation}}
\setlength{\emergencystretch}{1.5em}
\clubpenalty=8000
\widowpenalty=8000

\pdfbookmark[0]{Supplemental Material}{supplement}
\phantomsection\label{sm:start}
\begin{center}
{\Large\bfseries Supplemental Material\par}
\smallskip
{\large The Query Cost of Coherently Ordering Quantum Gates\par}
\par\vspace{.8\baselineskip}
\begin{minipage}{.86\linewidth}
\setlength{\parskip}{2pt}
\smitem{sm:app:routing}{Routing, optimal measurements, and examples}
\smitem{sm:app:path}{Details of the lower bounds}
\smitem{sm:app:full}{Permutation coverage and query thresholds}
\smitem{sm:app:classes}{Applying the bound to controlled circuits}
\smitem{sm:app:other}{Other query models}
\smitem{sm:app:channel}{Channels and access to the environment}
\end{minipage}
\end{center}

\section{Routing, optimal measurements, and examples}\label{sm:app:routing}

We use \(n\) gate labels, a \(d\)-dimensional target \(T\), and a control \(C\) indexing \(k\) distinct orders \(\cP=(\pi_r)_{r=1}^k\).
A word \(w\) covers \(\pi_r\), written \(\pi_r\preceq w\), when some increasing sequence of positions in \(w\) spells \(\pi_r\).
Write \(S=\SCS(\cP)\) for the shortest length covering all orders, \(\cA_m\) for the words of length at most \(m\), and \(\Delta(X)\) for distributions on a finite set \(X\).
The gates \(U=(U_i)_{i=1}^n\) are arbitrary unitaries.
The desired channel is \(\cW_U=\Ad_{W(U)}\), with \(\Ad_V(\rho)=V\rho V^\dagger\) and
\begin{equation}\label{sm:eq:W}
 W(U)=\sum_{r=1}^k\proj r_C\otimes U_{\pi_r(n)}\cdots U_{\pi_r(1)} .
\end{equation}

\subsection{Coherent routing}

Fix a word \(w\) and a nonempty set \(A\subseteq[k]\) of covered indices.
For each \(r\in A\), choose increasing positions in \(w\) spelling \(\pi_r\).
In control branch \(r\), apply each selected call to \(T\).
For an unselected call to \(U_i\), swap \(T\) with an auxiliary register \(D_i\simeq T\) before the call and swap back afterwards.
Both swaps are controlled by the known selection rule.
The rule can be evaluated and uncomputed without calling any gate.

Let \(m_i\) be the number of occurrences of \(i\) in \(w\), and initialize each \(D_i\) in a fixed state \(\ket{0}\).
On the subspace with control in \(A\), the joint output on a pure input \(\ket{\psi}\) is
\[
 W(U)\ket{\psi}\ \otimes\ \bigotimes_{i=1}^n U_i^{m_i-1}\ket{0}_{D_i}.
\]
The auxiliary factor is independent of the branch, even when a reference is present.
Tracing it out implements \(\cW_U\) on the entire subspace.
Taking \(A=[k]\) and a shortest common word proves the upper bound in Theorem~\ref{thm:exact}.

\subsection{Equalizing coverage}\label{sm:app:balance}

The fractional coverage and its dual, by finite minimax, are
\begin{equation}\label{sm:eq:q}
 q_m=\max_{\nu\in\Delta(\cA_m)}\ \min_{r\in[k]}\ \Pr_{w\sim\nu}(\pi_r\preceq w)
     =\min_{p\in\Delta([k])}\ \max_{w\in\cA_m}\ \sum_{r:\,\pi_r\preceq w}p_r .
\end{equation}
Write \(q=q_m>0\). For a maximizing distribution \(\nu\) in~\eqref{sm:eq:q}, set
\(c_r=\Pr_\nu(\pi_r\preceq w)\ge q\).
After drawing \(w\), retain each covered index \(r\) independently with probability \(q/c_r\).
This defines a finite distribution \((\lambda_a)_a\) over pairs \((w_a,A_a)\) consisting of a word and a subset of its covered indices.
With
\(P_a=\sum_{r\in A_a}\proj r_C\otimes I_T\), we have
\begin{equation}\label{sm:eq:balance}
 \sum_a\lambda_a P_a=qI_{CT}.
\end{equation}
Only the design of the measurement uses this sampling rule. In the adaptive circuit the measurement outcome determines the word.

In fact at most \(k\) pairs are needed.
Fix minimizing weights \(p\) in~\eqref{sm:eq:q}.
Every \(A_a\) has weight \(p(A_a)=\sum_{r\in A_a}p_r\le q\), and their average weight is \(q\) by~\eqref{sm:eq:balance}.
Thus every pair of positive probability has \(p(A_a)=q\).
The indicator vectors \(\mathbf1_{A_a}\in\mathbb R^k\) lie in the affine hyperplane \(p\cdot x=q\).
Carath\'eodory's theorem in dimension at most \(k-1\) gives a convex combination of at most \(k\) of them with the same mean \(q\mathbf1\), where \(\mathbf1\) is the all-ones vector.

\subsection{From coverage to diamond error}\label{sm:app:upper}

A channel \(\mathcal D\) has Kraus operators \(L_j\) if \(\mathcal D(\rho)=\sum_j L_j\rho L_j^\dagger\) and \(\sum_j L_j^\dagger L_j=I\).
If a unit vector of coefficients \((z_j)_j\) satisfies \(\sum_j z_j L_j=\sqrt{s}\,V\) for an isometry \(V\), complete that row to a unitary matrix.
Mixing the Kraus operators with this matrix leaves \(\mathcal D\) unchanged.
Its first Kraus operator is now \(\sqrt{s}\,V\).
Consequently
\begin{equation}\label{sm:eq:mixture}
 \mathcal D=s\,\Ad_V+(1-s)\mathcal N,\qquad
 \tfrac12\|\mathcal D-\Ad_V\|_\diamond\le 1-s,
\end{equation}
where \(\Ad_V(\rho)=V\rho V^\dagger\) and \(\mathcal N\) is a channel.
Indeed the remaining operators satisfy \(\sum_{j>1} L_j^{\prime\dagger}L'_j=(1-s)I\) after mixing, and any two channels have half-diamond distance at most one.
This decomposition need not provide a physical flag identifying the ideal component.

\smparagraph{Adaptive choice.}
Use \(K_a=\sqrt{\lambda_a/q}\,P_a\).
Equation~\eqref{sm:eq:balance} gives \(\sum_a K_a^\dagger K_a=I\) for this measurement.
On outcome \(a\) the input is supported on \(P_a\), so routing gives Kraus operators \(W(U)K_a\).
The row \((\sqrt{\lambda_a})_a\) yields
\[
 \sum_a \sqrt{\lambda_a}\, W(U)K_a
 =\frac{W(U)}{\sqrt q}\sum_a\lambda_aP_a=\sqrt q\,W(U).
\]
Equation~\eqref{sm:eq:mixture} proves the adaptive upper bound.
This particular circuit has error exactly \(1-q\) at every dimension.
For any normalized \(\ket{\psi}_T\), apply it to \(\ket{\chi}=\sum_r\sqrt{p_r}\ket r_C\ket\psi_T\).
The probability of projecting onto \(W(U)\ket{\chi}\) is
\(\sum_a\lambda_a p(A_a)^2/q=q\). The ideal channel passes with certainty.

\smparagraph{Preselection.}
Draw \(a\) with probability \(\lambda_a\), then measure \(\{P_a,I-P_a\}\).
On the first outcome route the target, and on the second execute the same word on auxiliary registers while leaving the principal registers unchanged.
The first outcomes contribute Kraus operators \(\sqrt{\lambda_a}W(U)P_a\).
The row with entries \(\sqrt{\lambda_a}\) on these operators and zero elsewhere gives \(qW(U)\).
Equation~\eqref{sm:eq:mixture} now gives error at most \(1-q^2\).
When \(q=0\), both error upper bounds are automatic.

\subsection{Symmetry, examples and exact costs}\label{sm:app:examples}

Suppose a group of label permutations preserves \(\cP\) and acts transitively on it, so that some relabeling sends any given order to any other.
If \(C_m\) is the largest number of members of \(\cP\) covered by a single word of length at most \(m\), then \(q_m=C_m/k\).
Uniform weights on the orders give the upper bound in~\eqref{sm:eq:q}.
Uniformly relabeling a maximizing word makes all coverage probabilities equal to their mean \(C_m/k\).
This applies both to the family \(\Perm_n\) of all permutations and to the \(n\) cyclic rotations of a fixed order.

A word covering \(s\) distinct rotations must have length at least \(n+s-1\).
The rotations start with different labels, one of which first appears at position at least \(s\) and still needs \(n-1\) calls after it.
A permutation followed by its first \(s-1\) labels attains the bound.
Thus \(S=2n-1\) and, for \(n\le m\le 2n-1\), \(q_m=(m-n+1)/n\).

For two orders, a longest common subsequence of length \(\ell\) gives \(S=2n-\ell\).
The embeddings can share at most \(\ell\) slots, and merging the orders at the matches attains equality.
At \(n\le m<S\), only one order fits per word, so uniform sampling is optimal with \(q_m=1/2\).
Below \(n\), \(q_m=0\) for every family.
The difference of the two limiting errors is \(q_m(1-q_m)\), at most \(1/4\), with equality throughout that two-order interval.
For \(n=m=2\), \(d=1024\), we have \(\eta=(2m+1)/\sqrt d=5/32\).
Hence the preselected lower bound is \(1-(1/2+5/32)^2=583/1024\), which exceeds the adaptive upper bound by \(71/1024\).
The fixed-word lower bound is \(1-(5/32)^2=999/1024\).

\section{Details of the lower bounds}\label{sm:app:path}

\subsection{A hidden path in random permutation gates}
We first test a single order.
The same distribution of gates will serve for every such test, which lets us combine them coherently in Sec.~\ref{sm:app:converse}.
The use of random permutation chains is related to lower bounds on parallel query depth~\cite{chia}.
Here the relevant progress variable is the prefix of a specified order matched along a classical history.

Write \([d]=\{1,\ldots,d\}\). Let \(U_1,\ldots,U_n\) be independent uniform permutations of \([d]\), identified with their permutation matrices by \(U_i\ket x=\ket{U_i(x)}\).
Fix a public start \(x_0\in[d]\).
For \(\pi=\pi_r\), define \(x_j=U_{\pi(j)}(x_{j-1})\) for \(1\le j\le n\).
The correct final target on input \(\ket r_C\ket{x_0}_T\) is \(\ket{x_n}\).

\begin{lemma}[Endpoint of a missed order]\label{sm:lem:path}
On this input, let \(w\) be the terminal word and \(Y\) the result of a basis measurement of the output target.
For every budget-\(m\) adaptive circuit,
\begin{equation}\label{sm:eq:path}
 \E_U\Pr\{\pi\miss w,\ Y=x_n\mid U\}\le \frac{(2m+1)^2}{d}.
\end{equation}
The bound also holds with local control and inverse calls.
\end{lemma}

\begin{proof}
\emph{Sampling the path first.}
Let \(\tau_{a,b}\) exchange \(a,b\in[d]\), with \(\tau_{a,a}=I\).
Draw \(x_1,\ldots,x_n\) uniformly from \([d]\) and base permutations \(B_1,\ldots,B_n\) uniformly from \(\Perm_d\), all mutually independent.
For \(i=\pi(j)\) set
\begin{equation}\label{sm:eq:couple}
 U_i=\tau_{B_i(x_{j-1}),\,x_j}\,B_i .
\end{equation}
Figure~\ref{sm:fig:couple} shows the exchange.
For fixed \(x_{j-1}\) and \(x_j\), the result is uniform over permutations mapping \(x_{j-1}\) to \(x_j\).
Each such permutation has exactly \(d\) preimages \(B_i\), one for each possible \(B_i(x_{j-1})\).
Each tuple \(U\) specifies a unique path from \(x_0\). The tuple has probability
\(d^{-n}((d-1)!)^{-n}=(d!)^{-n}\), since each label occurs once. This is precisely the required product law. The path points may coincide.

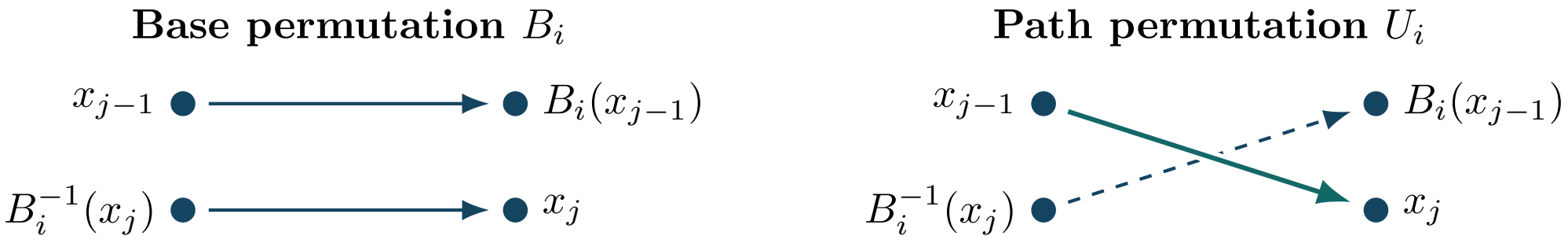
\begin{figure}[ht]
\centering
\begin{tikzpicture}[x=1cm,y=.71cm,font=\normalsize,>=Latex,
  point/.style={circle,fill=ink,inner sep=2.1pt},
  edge/.style={->,thick,shorten <=3pt,shorten >=3pt}]
\foreach \off in {0,7.25}{
 \begin{scope}[shift={(\off,0)}]
 \node[point,label=left:{$x_{j-1}$}] (p) at (0,0) {};
 \node[point,label=left:{$B_i^{-1}(x_j)$}] (q) at (0,-1.26) {};
 \node[point,label=right:{$B_i(x_{j-1})$}] (v) at (2.8,0) {};
 \node[point,label=right:{$x_j$}] (u) at (2.8,-1.26) {};
 \ifdim\off pt=0pt
   \node[font=\normalsize\bfseries] at (1.40,.90) {Base permutation \(B_i\)};
   \draw[edge,ink] (p)--(v);
   \draw[edge,ink] (q)--(u);
 \else
   \node[font=\normalsize\bfseries] at (1.40,.90) {Path permutation \(U_i\)};
   \draw[edge,dashed,ink] (q)--(v);
   \draw[edge,active,line width=1.15pt,preaction={draw=white,line width=3.2pt}] (p)--(u);
 \fi
 \end{scope}}
\end{tikzpicture}
\caption{\textbf{Coupling a query to a hidden path.} Exchanging two outputs makes \(U_i(x_{j-1})=x_j\) and preserves bijectivity. If \(B_i(x_{j-1})=x_j\), no change is needed. The comparison circuit uses \(B_i\) while both path points are hidden.}
\label{sm:fig:couple}
\end{figure}

\emph{Recording progress.}
Represent the computation by isometries on a larger space, retaining a private copy of each classical label choice and stop decision in an orthogonal history register.
To do this, group the operations before a call into a quantum instrument, a collection of completely positive maps indexed by the next label or stop, whose sum preserves trace.
Keep all other outcomes in the memory needed by later operations and purify discarded registers.
The history register is never erased.
Its sectors have unnormalized vectors whose squared norms are their probabilities.
A terminated history is padded to \(m\) stages by identities with no labels.
This representation preserves the classical choice of labels.

For the history \(h\) just before a choice, let \(t(h)\) be the number of letters matched by greedily reading \(\pi\) in the word so far.
The count increases by one precisely when the next label is \(\pi(t(h)+1)\) and \(t(h)<n\).
Choosing each match as early as possible leaves the longest available suffix, so a terminal history covers \(\pi\) exactly when \(t(h)=n\).

\emph{Comparison circuit.}
For a call to \(i=\pi(j)\) after \(h\), replace \(U_i\) by \(B_i\) if \(j>t(h)+1\), using the corresponding inverse or controlled operation where appropriate.
Keep the original gate otherwise.
For fixed base permutations the comparison vector in history \(h\) depends on the path only through \(x_0,\ldots,x_{t(h)}\).
This follows by induction.
Known operations and base queries introduce no path dependence.
A retained query with \(j\le t(h)\) uses only those points, and one with \(j=t(h)+1\) introduces at most the point added to the matched prefix.
The induction applies to unnormalized vectors, so it requires no assumption about the posterior distribution given an observed history.

\emph{Cost of one replacement.}
Let \(g\) denote the history \(h\) extended by the current choice. Write \(v_g\) for its unnormalized comparison vector just before the query, with \(t(h)\) matches so far.
For a replaced call, fix the sector, then average over the original sampling law conditional on \(B=(B_i)_i\) and the exposed prefix. We do not condition on observing the sector.
Both \(a=B_i(x_{j-1})\) and \(b=x_j\) are then independent uniform points.
With \(\ket{s}=d^{-1/2}\sum_{x=1}^d\ket x\),
\begin{equation}\label{sm:eq:swap}
 \E_{a,b}\big[(\tau_{a,b}-I)^\dagger(\tau_{a,b}-I)\big]
 =2\E_{a,b}\big[(\ket a-\ket b)(\bra a-\bra b)\big]
 =\frac4d(I-\proj s).
\end{equation}
The forward difference is \((\tau_{a,b}-I)B_i\), and the inverse difference is \(B_i^\dagger(\tau_{a,b}-I)\).
Equation~\eqref{sm:eq:swap} bounds the conditional mean squared norm of either difference acting on \(v_g\) by \(4\|v_g\|^2/d\), including arbitrary memory.
For a locally controlled call the estimate holds separately on each control subspace, with zero cost on the disabled subspace.

\emph{Accumulating the differences.}
Use the norm \(\|v\|_{\mathrm{av}}=(\E_{B,x}\|v\|^2)^{1/2}\).
For the comparison prefix, summing over the orthogonal sectors and using \(\sum_g\|v_g\|^2=1\) bounds the change at any one stage by \(2/\sqrt d\) in this norm.
Telescope between circuits with a comparison prefix and a real suffix.
At each step the common suffix preserves norms, hence the real and comparison final vectors satisfy
\[
 \|\psi_{\mathrm{real}}-\psi_{\mathrm{comp}}\|_{\mathrm{av}}\le 2m/\sqrt d .
\]
Let \(M\) project onto terminal sectors missing \(\pi\) and target value \(x_n\).
In each such comparison sector \(x_n\) is uniform and independent of the unnormalized vector for fixed \(B\) and exposed prefix.
The mean target projector is \(I/d\), so \(\|M\psi_{\mathrm{comp}}\|_{\mathrm{av}}\le 1/\sqrt d\).
Applying the triangle inequality and squaring gives~\eqref{sm:eq:path}.
\end{proof}

\subsection{Exactness makes the word independent of the input}
Fix the gates \(U\). A classical event \(H\) in a deterministic exact simulation defines a completely positive subchannel \(\mathcal E_{U,H}\) with
\(\mathcal E_{U,H}+\mathcal E_{U,H^c}=\cW_U\).
To see the constraint this imposes, apply both sides to half of a maximally entangled state.
The resulting positive operators, called normalized Choi matrices, sum to the rank-one projector associated with \(W(U)\).
Each is proportional to that projector.
Since the Choi matrix determines the map, there is a probability \(\mu_U(H)\) such that
\begin{equation}\label{sm:eq:rank}
 \mathcal E_{U,H}=\mu_U(H)\,\cW_U .
\end{equation}
In particular, the probability law \(\mu_U\) of the word may depend on the gates but is common to all inputs.

\smparagraph{A sharper threshold for adaptation.}
For a budget \(m<S\), apply Lemma~\ref{sm:lem:path} on each basis input.
By~\eqref{sm:eq:rank}, missing order \(r\) and producing its correct endpoint has probability \(\mu_U\{w:\pi_r\miss w\}\).
Let \(p\) minimize~\eqref{sm:eq:q}.
Every word misses weight at least \(1-q_m\).
Thus
\begin{equation}\label{sm:eq:exactfinite}
 1-q_m\le \E_U\sum_r p_r\,\mu_U\{w:\pi_r\miss w\}
       \le (2m+1)^2/d.
\end{equation}
All expectations use the same product law of \(U\).
The order-specific couplings of Sec.~\ref{sm:app:path} are needed only to prove the individual estimates.
At budget \(S-1\), the refined sufficient condition is
\[
 d>\frac{(2S-1)^2}{1-q_{S-1}} .
\]
Uniform weights in~\eqref{sm:eq:q} give \(1-q_{S-1}\ge 1/k\), recovering the adaptive threshold in Theorem~\ref{thm:exact}. Any smaller budget is also allowed at \(S-1\).

For the full permutation family the denominator can be very small.
By the classical estimate \(S=(1-o(1))n^2\) discussed below, \(S-1\) accommodates \(\lfloor 3n/4\rfloor\) full sweeps for large \(n\).
The descent bound in Sec.~\ref{sm:app:sweep} gives \(1-q_{S-1}\le e^{-\Omega(n)}\).
Consequently this particular sufficient threshold grows at least exponentially. It gives no lower bound on the dimension needed for exact optimality.

\subsection{A coherent test for approximate simulation}\label{sm:app:converse}

For every \(r\), let \(y_r(U)=(U_{\pi_r(n)}\circ\cdots\circ U_{\pi_r(1)})(x_0)\) denote the endpoint of the corresponding permutation path.
With a reference \(R\) inaccessible to the circuit and any weights \(p\in\Delta([k])\), use the input and ideal output
\begin{align}
 \ket{\Phi_p}&=\sum_r\sqrt{p_r}\ket r_R\ket r_C\ket{x_0}_T,\nonumber\\
 \ket{\Psi_{p,U}}&=\sum_r\sqrt{p_r}\ket r_R\ket r_C\ket{y_r(U)}_T .
 \label{sm:eq:test}
\end{align}
The reference distinguishes the tested branches even if some endpoints coincide.
Let \(F_p(U)\) be the probability that the output passes the projection onto \(\ket{\Psi_{p,U}}\).
Since the ideal output passes with certainty, a circuit of error at most \(\eps\) must have \(F_p(U)\ge1-\eps\) for every \(U\).

\begin{lemma}[Acceptance and coverage]\label{sm:lem:test}
For each word let \(b_w=\sum_{r:\pi_r\preceq w}p_r\), and let \(b=\max_{w\in\cA_m} b_w\). With \(\eta=(2m+1)/\sqrt d\),
\begin{equation}\label{sm:eq:testbound}
 \E_U F_p(U)\le
 \begin{cases}
  (\sqrt b+\eta)^2 & \text{for adaptive schedules},\\
  (b+\eta)^2       & \text{for preselected schedules}.
 \end{cases}
\end{equation}
\end{lemma}
\begin{proof}
In the purified history representation of Sec.~\ref{sm:app:path}, the terminal vector is
\[
 v(U)=\sum_{r,h}\sqrt{p_r}\ket r_R\ket h_H\,v_{r,h}(U),
 \qquad \sum_h\|v_{r,h}(U)\|^2=1\quad\text{for each }r .
\]
Here \(H\) stores the history, \(w(h)\) is its word, and \(v_{r,h}\) includes the principal output and remaining memory on basis input \(r\).
Split \(v=v_{\mathrm{cov}}+v_{\mathrm{miss}}\) according to whether \(\pi_r\preceq w(h)\).
The partial inner product \(L_U=\bra{\Psi_{p,U}}\otimes I\) on the principal output and reference leaves the history and memory intact.
Then \(F_p(U)=\|L_Uv\|^2\).

In any sector of word \(w\), the restriction of \(L_U\) to covered reference labels has norm \(\sqrt{b_w}\). Orthogonality of the histories gives
\(\|L_Uv_{\mathrm{cov}}\|^2\le b\|v_{\mathrm{cov}}\|^2\le b\).
For preselection, record the initial draw in \(H\). If its law is \(\nu\), then
\(\sum_{h:w(h)=w}\|v_{r,h}\|^2=\nu_w\) for every \(r\). Hence the squared norm of the covered part for that word is \(\nu_w b_w\). Applying \(L_U\) costs another factor \(b_w\), giving
\(\|L_Uv_{\mathrm{cov}}\|^2\le\sum_w\nu_w b_w^2\le b^2\).

On the missed part, first project onto \(T=y_r(U)\) conditional on the reference label \(r\).
This leaves the subsequent inner product unchanged.
As \(L_U\) is a contraction, Lemma~\ref{sm:lem:path} yields
\[
 \E_U\|L_Uv_{\mathrm{miss}}\|^2
 \le\sum_r p_r\,\E_U\Pr\{\pi_r\miss w,\ Y=y_r(U)\mid U,\text{ input }r\}
 \le\eta^2 .
\]
The triangle inequality in the averaged norm proves both bounds. No input independence of adaptive histories has been used.
\end{proof}
Taking the minimizing distribution in Eq.~\eqref{sm:eq:q} gives \(b=q_m\). The input can be embedded in a reference of dimension \(kd\) by appending a fixed state.

\section{Permutation coverage and query thresholds}\label{sm:app:full}
Write \(\Perm_n\) for the family of all permutations of the \(n\) labels.
Kleitman and Kwiatkowski~\cite{kleitman} give the lower bound \(n^2-O_\alpha(n^{7/4+\alpha})\) for every \(\alpha>0\).
Repeating \(1,\ldots,n\) a total of \(n\) times suffices.
Shorter constructions are known~\cite{tan}.
These bounds give \(\SCS(\Perm_n)=(1-o(1))n^2\) and, by taking a smaller exponent increment, the little-\(o\) remainder in the Facchini--Perdrix conjecture~\cite{facchini}.

We refine Theorem~\ref{thm:sharp}. Fix \(0<\eps<1\), and let \(Q_\eps(n,d)\) be the least budget attaining error at most \(\eps\) on \(\Perm_n\) in either randomized model. Uniformly for \(d\ge16n^4/(1-\eps)\),
\begin{equation}\label{sm:eq:window}
 \frac{n^2}{2}-O\!\left(n^{3/2}\sqrt{\log n}\right)
 \ \le\ Q_\eps(n,d)\ \le\
 \frac{n^2}{2}+O_\eps(n^{3/2}).
\end{equation}

\subsection{The upper bound by random sweeps}\label{sm:app:sweep}

Choose a uniform random ordering of the labels and repeat that same ordering \(t\) times.
Replace each label of a requested permutation by its position in the chosen ordering.
A \emph{descent} is a position at which this rank exceeds the next rank.
Greedy matching uses a new sweep exactly at each descent.
Thus the permutation is missed precisely if its descent count \(Z\) is at least \(t\).

For any specified order the ranks form a uniform permutation.
Generate them by ranking \(n\) independent uniform random variables on \([0,1]\).
Then \(\E Z=(n-1)/2\), and changing one variable can change only its two adjacent comparisons.
The bounded differences inequality~\cite{mcdiarmid} gives
\[
 \Pr\{Z-\E Z\ge u\}\le \exp[-u^2/(2n)] .
\]
For \(0<\eps<1\) take
\begin{equation}\label{sm:eq:sweep}
 t=\min\!\left\{n,\left\lceil\frac{n-1}{2}
             +\sqrt{2n\log(2/\eps)}\,\right\rceil\right\}.
\end{equation}
All logarithms are natural.
The miss probability is at most \(\eps/2\), and it vanishes for \(t=n\).
Since \(1-q_{nt}^2\le2(1-q_{nt})\), Theorem~\ref{thm:frac} gives error at most \(\eps\) with \(nt\) calls for either randomized class in every dimension.
This proves the upper bound in~\eqref{sm:eq:window}.

Replacing \(2/\eps\) by \(2k\) in~\eqref{sm:eq:sweep} gives a fixed word for exact simulation.
Indeed the probability of missing any requested order is then at most \(1/2\) by the union bound.
In particular if \(\log k=o(n)\) the exact cost is at most \((1/2+o(1))n^2\).
For all permutations the same leading approximation cost holds for \(\eps=\eps_n\to0\) with \(\log(1/\eps_n)=o(n)\).
For the latter claim the same upper bound follows directly from the sweep count. The lower bound holds whenever \(d\ge16n^4/(1-\eps_n)\) eventually, since the coverage bound below tends to zero and \((1-\eps_n)/4\) stays bounded away from zero.

\subsection{A quantitative coverage estimate}\label{sm:app:blocks}

Hunter's weighted automata bound~\cite[Theorem~2]{hunter} implies exponential decay of coverage below \((1/2-\gamma)n^2\) for fixed \(\gamma>0\).
On an \(n\)-letter alphabet, a length-\(n\) permutation pattern uses every letter, so its occurrence is literal subsequence containment.
We give a quantitative version using the next-occurrence ranks in Hunter's argument.
We allow consecutive groups of slots to be used in any internal order.
This relaxation will also reduce the number of schedules we must count.

Partition a word of length \(m\ge1\) into \(L=\lceil m/B\rceil\) consecutive blocks of at most \(B\) slots, with \(1\le B\le n\).
Retain only the set of labels \(D_s\) in each block \(s\).
Say a permutation \(\pi\) \emph{fits} \((D_1,\ldots,D_L)\) if there are indices
\(1\le s_1\le\cdots\le s_n\le L\) with \(\pi(j)\in D_{s_j}\). Every covered permutation fits. For \(B=1\) the two conditions agree because the labels of \(\pi\) are distinct.

\begin{lemma}[Coverage with unordered blocks]\label{sm:lem:blocks}
Let \(\pi\) be uniform on \(\Perm_n\). For any fixed sets \(D_1,\ldots,D_L\subseteq[n]\) of size at most \(B\) and \(u>0\), if
\begin{equation}\label{sm:eq:blockcond}
 B(L-1+n) \le \frac{n(n+1)}{2}-3n^{3/2}\sqrt{u/2},
\end{equation}
then \(\Pr\{\pi\text{ fits}\}\le(nL+1)e^{-u}\).
\end{lemma}
\begin{proof}
At each starting block \(s\), rank the \(n\) labels by the first block at or after \(s\) that contains them.
Put absent labels last and break ties by label.
Denote the rank of \(i\) by \(\rho_s(i)\in[n]\).
Starting at \(s_0=1\), match \(\pi(j)\) to the first possible block \(s_j\ge s_{j-1}\).
This greedy rule succeeds whenever the permutation fits.
After a failure keep the current block for defining subsequent ranks.
Put \(X_j=\rho_{s_{j-1}}(\pi(j))\).
On success,
\begin{equation}\label{sm:eq:rankcost}
 X_j\le B(s_j-s_{j-1}+1),\qquad
 \sum_{j=1}^n X_j\le B(L-1+n).
\end{equation}
Indeed, all labels up to rank \(X_j\) occur between those two block indices, inclusive.

Let \(\mathcal F_{j-1}\) denote the first \(j-1\) revealed letters.
The remaining set \(R_j\) has size \(h=n-j+1\).
For a \emph{fixed} \(s\), the values \(\{\rho_s(i):i\in R_j\}\) are marginally a uniform sample of size \(h\) without replacement from \([n]\).
Hoeffding's inequality for such samples~\cite{hoeffding} gives
\[
 \Pr\!\left\{\frac1h\sum_{i\in R_j}\rho_s(i)
        <\frac{n+1}{2}-n\sqrt{\frac{u}{2h}}\right\}\le e^{-u}.
\]
Except on an event of probability at most \(nL e^{-u}\), every one of these means is at least the stated threshold.
This step allows the actual starting block to depend on the previous letters.
Since the next letter is conditionally uniform on \(R_j\), the conditional mean \(\mu_j=\E[X_j\mid\mathcal F_{j-1}]\) is exactly the remaining mean for \(s=s_{j-1}\).
Outside the exceptional event,
\[
 \sum_j\mu_j\ge\frac{n(n+1)}2-2n^{3/2}\sqrt{u/2},
\]
using \(\sum_{h=1}^n h^{-1/2}\le2\sqrt n\).

Finally \(X_j-\mu_j\) has conditional mean zero and conditional range of length at most \(n\). Iterating Hoeffding's exponential moment bound gives
\(\E\exp[-\lambda\sum_j(X_j-\mu_j)]\le\exp(\lambda^2 n^3/8)\) for \(\lambda>0\). Optimizing Markov's inequality yields
\[
 \Pr\!\left\{\sum_j(X_j-\mu_j)\le -n^{3/2}\sqrt{u/2}\right\}\le e^{-u}.
\]
Combining these two exceptional probabilities with~\eqref{sm:eq:rankcost} proves the lemma.
\end{proof}

\subsection{Completing the lower bounds in Theorem 3}

Write \(\beta=(1-\eps)/4\).
If no word of length \(m\le(n^2-1)/2\) covers weight more than \(\beta\) under some distribution on the orders, then \(d\ge16n^4/(1-\eps)\) implies \(\eta\le\sqrt{1-\eps}/4\).
Lemma~\ref{sm:lem:test} gives
\begin{equation}\label{sm:eq:reject}
 \E_U F_p(U)\le(\sqrt\beta+\eta)^2
 \le\tfrac9{16}(1-\eps)<1-\eps .
\end{equation}
Thus even the adaptive class fails at this budget. Shorter words can always be extended to length \(m\).

\smparagraph{All orders.}
Take \(B=1\), \(u=5\log n\) and \(m=\lfloor n^2/2-6n^{3/2}\sqrt{\log n}\rfloor\).
For large \(n\), \(L=m\) and~\eqref{sm:eq:blockcond} holds because \(3\sqrt{5/2}<6\).
Uniform weights give coverage at most \((nm+1)n^{-5}=o(1)\) for every word.
Equation~\eqref{sm:eq:reject} proves the lower bound in~\eqref{sm:eq:window}.

\smparagraph{A linear number of orders.}
Fix \(0<c<1/2\), let \(\gamma=1/2-c\) and set
\[
 m=\lfloor cn^2\rfloor,\qquad B=\lfloor\gamma n/4\rfloor,\qquad
 L=\lceil m/B\rceil,\qquad u=\gamma^2 n/32 .
\]
For all sufficiently large \(n\), \(B\ge1\), \(L=O_c(n)\), and
\[
 B(L-1+n)<m+Bn\le(1/2-3\gamma/4)n^2,\qquad
 3n^{3/2}\sqrt{u/2}=3\gamma n^2/8 .
\]
By Lemma~\ref{sm:lem:blocks}, a uniform permutation fits any one list of sets with probability at most \(e^{-a n}\), where \(a=\gamma^2/64\) for large \(n\).

There are at most \(2^{nL}\) such lists, since each set is a subset of \([n]\).
Draw \(k=\lceil A n\rceil\) independent uniform permutations.
For a given list, the probability that at least \(\beta k\) of them fit is at most \(2^k e^{-an\beta k}\), by summing over subsets of \(\lceil\beta k\rceil\) indices.
If \(L\le H_c n\), choose \(A>H_c\log(2)/(a\beta)\).
The probability that any list fits that many orders is at most
\[
 \exp\!\big((nL+k)\log 2-an\beta k\big)=o(1).
\]
Duplicates occur with probability at most \(\binom{k}{2}/n!=o(1)\).
Thus some \(k\) distinct orders give every word coverage below \(\beta\) under uniform weights, proving the claim by~\eqref{sm:eq:reject}.
Conversely, concatenation costs \(kn\) calls, so a lower bound above \(cn^2\) requires \(k>cn\).

With coherent label access, compute \(\pi_r(j)\) reversibly from \(r\), call \(\SELECT(U)\), and uncompute the label for each \(j\).
This implements~\eqref{sm:eq:W} in \(n\) calls.
At the sufficient dimension for the small family the control and target use \(\lceil\log_2 k\rceil\) and \(\lceil\log_2 d\rceil\) qubits, respectively.

\section{Applying the bound to controlled circuits}\label{sm:app:classes}

We use ordinary simulation (Definition 1 of Ref.~\cite{mothe}). The simulator has fixed order (QC-FO, Definition 4), with arbitrary memory between consecutive slots of its fixed word.
The simulated circuit uses each argument once. Under classical control (QC-CC, Definition 5), an instrument at each ordered history selects the next unused label. Under quantum control (QC-QC, Definition 6), the control can be coherent across states \(\ket{H,i}\), where \(H\) is the set of labels already used and \(i\notin H\) is next [Eq.~(C16) of Ref.~\cite{mothe}]. The latter class includes the former~\cite{mothe,wechs}.
In both problems a simulator may depend on the given superchannel, on \(n\), and on \(d\).
For each such superchannel, minimize the number of slots in a single fixed-order circuit that reproduces its output channel for \emph{every} allowed tuple of arguments.
Take the supremum of these minima over the specified class, allowing arbitrary finite global input, output, and memory dimensions.
The slots have common input and output dimension \(d\).
All uses count, including any returned as a separate resource. We impose no additional requirement to simulate extensions of the arguments by side systems.

\smparagraph{One witness for both lower bounds.}
Let \(\mathcal A_1,\ldots,\mathcal A_n\) be the channel arguments.
Use an order register with basis \(\{\ket{\pi}:\pi\in\Perm_n\}\) as part of the global input and output.
Write \(\rho_{\pi\pi}=(\bra\pi\otimes I_T)\rho(\ket\pi\otimes I_T)\) for an unnormalized diagonal block.
Consider the superchannel whose output acts by
\begin{equation}\label{sm:eq:witness}
 \rho\longmapsto \sum_{\pi\in\Perm_n}\proj{\pi}\otimes
 (\mathcal A_{\pi(n)}\circ\cdots\circ\mathcal A_{\pi(1)})(\rho_{\pi\pi}).
\end{equation}
Measure the order register, retain the answer in memory, and at step \(j\) request the \(j\)th letter of the retained permutation.
This implements the instruments of Definition 5 of Ref.~\cite{mothe}. In detail, group the initial outcomes by first label. At a later history with prefix \(h\), read the next letter from the stored permutation if its prefix is \(h\). Otherwise choose, for example, the least unused label. This completion makes each instrument trace preserving when summed over outcomes even on inconsistent memories. Finally output the stored order and the target.
The circuit has classical control of order and so is also in the class with quantum control of order.

The first simulation problem requires agreement for all channel arguments, the second for all unitary arguments. Both require agreement on the permutation gates of Lemma~\ref{sm:lem:path}.
The order is an input to one fixed circuit. If its word misses \(\pi\), supply \(\ket\pi\ket{x_0}\). Exactness of Eq.~\eqref{sm:eq:witness} forces the correct endpoint with probability one for every gate tuple.
At any \(m<S=\SCS(\Perm_n)\) this contradicts
\[
 \frac{(2m+1)^2}{d}\le\frac{(2S-1)^2}{d}
 \le \frac{(2n^2-1)^2}{4n^4}<1 .
\]
Thus \(S\) lower bounds both costs. This argument requires only the target marginal.

\smparagraph{An exact upper bound for classical control.}
Use a shortest common word \(w\) and keep the simulated classical history, the next requested label, and the quantum memory.
The first instrument prepares the first pending input and requests a label.
At each slot, conditionally swap the pending input into the slot if its label agrees with the request. On a mismatch use an independent dummy input, discard its output, and retain all simulated registers. On a match use the output to run the next instrument, or the final channel if all requests have been met.
The routing uses a classical flag, and all operations other than the slots are known channels on a fixed memory space, padded if necessary.
By induction the unnormalized conditional state of every simulated history, even with a reference, agrees with that in the original circuit after the same number of matched calls. Indeed a skipped trace-preserving map on a fresh register leaves that state unchanged, and a match applies exactly the prescribed map and instrument.
Each history selects distinct labels. Every possible prefix extends to a permutation, and the greedy embedding of a prefix is the initial part of the greedy embedding of any extension. Hence the next request can always be met, even if its label depends on the previous outputs.
After completion all remaining slots are dummy calls. This proves the upper bound \(M_{\rm C}\le S\) at every dimension, and equality for \(d\ge 4n^4\). The quantum upper bound \(M_{\rm Q}\le n^2\) follows from Theorem 2 of Ref.~\cite{mothe}.
The two costs concern different sets of channel arguments. The inequality \(M_{\rm C}\le M_{\rm Q}\) here follows from the common lower bound and the classical construction.

\smparagraph{Derivation.}
As disclosed in the Letter, OpenAI Codex (GPT-6) assisted in developing the common witness and the greedy simulation argument in this appendix.

\section{Other query models}\label{sm:app:other}

\subsection{Heralded exact simulation}

A heralded circuit has a success flag. Its success map must equal \(s(U)\cW_U\) for some \(s(U)\in[0,1]\). For \(m<S\),
\begin{equation}\label{sm:eq:herald}
 \inf_U s(U)\le\min\!\left\{1,\frac{(2m+1)^2}{d(1-q_m)}\right\}.
\end{equation}
By the Choi argument in~\eqref{sm:eq:rank}, successful words have an input-independent distribution of total mass \(s(U)\).
Each misses weight at least \(1-q_m\) for minimizing \(p\).
Repeat the argument in~\eqref{sm:eq:exactfinite} with the endpoint event restricted to successes.
This gives \((1-q_m)\E_U s(U)\le(2m+1)^2/d\) and hence~\eqref{sm:eq:herald}.

For a construction, delete \(a\) labels forming a set \(J\) from every order.
Let \(S_J\) be the shortest common supersequence length of the reduced orders, possibly zero.
A fixed circuit with \(a+S_J\) calls succeeds with probability \(d^{-2a}\).
For each deleted label \(i\), prepare \((I\otimes U_i)\ket{\Omega}_{AB}\) by one call, where \(\ket{\Omega}=d^{-1/2}\sum_{x=1}^d\ket{x,x}\).
The identity
\[
 (\bra{\Omega}_{TA}\otimes I_B)
  \big(\ket{\psi}_T\otimes(I_A\otimes U_i)\ket{\Omega}_{AB}\big)
 =d^{-1}U_i\ket{\psi}_B
\]
holds also with a reference.
Project \(TA\) onto \(\ket{\Omega}\) and swap \(B\) with \(T\) on success.
The target is transformed with amplitude \(1/d\) and the program registers end in \(\ket{\Omega}_{AB}\).

Route retained labels through a common word.
In the gaps, including both ends, insert the deleted gates by these projections in the required order for each branch.
Each gap's success operator \(K\) is a block diagonal contraction in the control, with identity where no insertion is needed.
Use \((I-K^\dagger K)^{1/2}\) as the failure operator.
A common success flag preserves coherence, since each branch consumes all \(a\) programs with identical final auxiliary states and amplitude \(d^{-a}\).

Among these constructions for \(n\le m<S\), minimize \(a\) subject to \(a+S_J\le m\).
Deleting all but one label always works.
This recovers success \(d^{-2}\) for two gates~\cite{facchini,bavaresco}.
For \(m<n\) and \(d\ge2\), success vanishes.
Each word omits a gate, and its success map is independent of that gate.
By~\eqref{sm:eq:rank} it must be proportional to distinct unitary channels as that gate varies, which forces the zero map.

\subsection{Positive call costs}

Let \(c_i>0\) be the cost of label \(i\) and \(S_c\) the minimum cost of a common word.
Any cheaper circuit misses an order in every history and uses at most \(M=\lceil S_c/\min_i c_i\rceil-1\) calls.
The proof of Theorem~\ref{thm:exact} gives optimum \(S_c\) if \(d>(2M+1)^2\) for fixed or preselected schedules, or \(d>k(2M+1)^2\) for adaptive schedules.
At cost budget \(b\), Theorem~\ref{thm:frac} uses the words of cost at most \(b\) in~\eqref{sm:eq:q} and the call bound \(m=\lfloor b/\min_i c_i\rfloor\) in \(\eta\).

\subsection{Orders with repeated labels}\label{sm:app:repeats}

Replace the permutations by strings of length \(\ell\ge1\) with equal multiplicity of each label across strings, allowing adjacent repeats.
Use these strings in~\eqref{sm:eq:W}--\eqref{sm:eq:q}, replacing the product in Eq.~\eqref{sm:eq:W} by \(U_{\pi_r(\ell)}\cdots U_{\pi_r(1)}\).
Each auxiliary register receives as many calls as its label count in the word minus its common multiplicity, so the constructions still work.

For the converse assume \(d\ge\ell\) and let \(D=\lfloor d/\ell\rfloor\ge1\).
On an \(\ell D\)-dimensional subspace use basis states \(\ket{j,x}\) with \(j\in\{0,\ldots,\ell-1\}\) and \(x\in[D]\).
Choose independent uniform permutations \(P_{i,j}\) on \([D]\) for every label and position.
Define one gate per label by
\[
 U_i\ket{j,x}=\ket{(j+1)\bmod\ell,\ P_{i,j}(x)}
\]
and use the identity on the remaining dimensions.
Starting at \(\ket{0,x_0}\), a tested string \(i_1\cdots i_\ell\) uses independent permutations \(P_{i_s,s-1}\) for its successive steps, even when \(i_s=i_{s+1}\).

Apply~\eqref{sm:eq:couple} separately to those position-dependent permutations, leaving all other blocks independent and unchanged.
The tuple still has the same law for every tested string.
On a call to \(i\), replace every block with \(i_s=i\) and \(s>t(h)+1\) by its base permutation.
A retained block can introduce at most the next point.
The replaced blocks have orthogonal input and output subspaces for both forward and inverse calls.
Thus~\eqref{sm:eq:swap} bounds their combined mean squared change by \(4/D\) times the squared norm of the query vector, even if neighboring blocks share a hidden point.
The final clock is zero and the last path point remains uniform on a missed string.
This proves~\eqref{sm:eq:path} with \(D\) in place of \(d\), and hence Theorems~\ref{thm:exact} and~\ref{thm:frac} and the heralded converse~\eqref{sm:eq:herald} with that replacement.

\section{Channels and access to the environment}\label{sm:app:channel}

\subsection{The channel to be simulated}

Let \(\mathcal U_i\) be an arbitrary quantum channel on \(T\), that is, a completely positive trace-preserving map with Kraus operators \(A_{i,a}\).
The switch for \(\cP\) has Kraus operators indexed by \(\mathbf a=(a_1,\ldots,a_n)\),
\begin{equation}\label{sm:eq:kraus}
 M_{\mathbf a}=\sum_r\proj r_C\otimes
 A_{\pi_r(n),a_{\pi_r(n)}}\cdots A_{\pi_r(1),a_{\pi_r(1)}} .
\end{equation}
In each term the same index \(a_i\) accompanies label \(i\) wherever it occurs.
This identifies the environment record that must agree between different orders.

A \emph{Stinespring isometry} for \(\mathcal U_i\) is a map \(V_i:T\to T\otimes E_i\) with \(V_i^\dagger V_i=I_T\) and \(\mathcal U_i(\rho)=\Tr_{E_i}(V_i\rho V_i^\dagger)\).
One choice is
\(V_i=\sum_a A_{i,a}\otimes\ket a_{E_i}\).
Applying these isometries in the selected order, with each acting only on the current target and appending its own environment, defines the isometry
\begin{equation}\label{sm:eq:iso}
 \mathcal V=\sum_{\mathbf a} M_{\mathbf a}\otimes
 \ket{a_1}_{E_1}\cdots\ket{a_n}_{E_n}.
\end{equation}
Tracing the environments yields~\eqref{sm:eq:kraus}.
After padding with zero operators, two Kraus descriptions differ by a unitary on the corresponding environment.
Such changes act on the same output factors in every branch and disappear under the trace.
Thus the switched channel depends only on the input channels.

\subsection{Direct isometry access}

\begin{proposition}\label{sm:prop:dilation}
Suppose that every call to label \(i\) gives the same unknown \(V_i\) with accessible environment of known dimension.
With forward calls, Theorems~\ref{thm:exact} and~\ref{thm:frac} hold with the same target dimensions both for the switched channel and for the channel \(\Ad_{\mathcal V}\) retaining one environment per label.
\end{proposition}
\begin{proof}
Use the routing of Sec.~\ref{sm:app:routing}.
For each label \(i\) with \(m_i\) slots, coherently permute its \(m_i\) environment outputs according to the control.
Place the output of the selected slot in \(E_i\) and arrange the other outputs in chronological order.
These are known permutations of equal-sized registers.
This extends the two-use exchange of Cheng and Li~\cite[Lemma~S3.1]{cheng}.

In each branch the target and selected environments undergo~\eqref{sm:eq:iso}.
The remaining registers for \(i\) contain the result of \(m_i-1\) successive applications of \(V_i\) to the same initial auxiliary state, in the same order on every branch.
They therefore factor from the selected output.
Equation~\eqref{sm:eq:mixture} applies with \(\mathcal V\) in place of \(W(U)\).
Tracing out environments cannot increase the error.

Conversely, restrict to \(V_i\ket{\psi}=U_i\ket{\psi}\otimes\ket0_{E_i}\).
Each such call uses one ordinary unitary query.
Discarding the fixed environments gives exactly the original task, so the unitary lower bounds apply.
\end{proof}

A useful mixed case follows.
A label occurring only once in a common word acts on the target in the same physical slot in every branch.
Its environment may be discarded immediately, since the final permutation never acts on it.
Consequently ordinary access suffices for exact synthesis if a common word repeats only labels promised unitary.
Access to a full dilation unitary and its inverse, as used in channel learning~\cite{arihara}, is a stronger resource than the forward isometries here.

\subsection{Ordinary channel access}

An ordinary call applies \(\mathcal U_i\) once and discards its environment.
Separate calls are memoryless.
If two branches send the target through different calls, the lost environments can carry a record of which call was used.
The permutation of environment registers in Proposition~\ref{sm:prop:dilation} is then unavailable.

For two channels, Bavaresco et al.~\cite{bavaresco} proved an obstruction when the number of uses of one channel is restricted.
Goldin~\cite{goldin} and D.~Li~\cite{li} obtained dimension-dependent lower bounds for approximation.
D.~Li~\cite{li} also ruled out exact universal simulation with finitely many calls.
Caisheng Cheng and Chenxu Li~\cite[Theorems~S2.7, S3.4 and Corollary~S3.10]{cheng} proved this impossibility independently and established the sharp fixed-error dependence on \(d\).

Let \(Q_{\rm sw}(d,\eps)\) denote the minimum total cost of the two-channel switch at worst-case half-diamond error at most \(\eps\) in their model.
The call counts are fixed and the order may depend on earlier outcomes.
For a general family, one pair whose order varies gives a lower bound.
For the upper bound only repeated labels need common environments.

\begin{proposition}\label{sm:prop:ordinary}
For \(d\ge2\) and a family containing two distinct orders, no finite ordinary-channel budget suffices for deterministic exact simulation.
For any such fixed family and fixed \(0<\eps<1/2\), the minimum budget at error \(\eps\) is \(\Theta_{\cP,\eps}(d^2)\) as \(d\to\infty\), including classical adaptation.
More precisely, let \(s\) count the slots whose label occurs once in a common word \(w\), and let \(b=|w|-s\).
For any \(\eps>0\), a fixed schedule achieves error at most \(\eps\) with at most
\begin{equation}\label{sm:eq:ordinary}
 s+b\left\lceil 2\pi^2d^2 b/\eps\right\rceil \quad\text{ordinary calls}.
\end{equation}
\end{proposition}

\begin{proof}
\emph{Lower bound.}
Two distinct orders must disagree on the relative order of some pair \(i,j\), since the pairwise comparisons determine a permutation.
Set all other channels to the identity, encode a qubit into the two corresponding control states, and decode after the simulation.
Complete the decoder on the orthogonal complement by preparing a fixed output.
In~\eqref{sm:eq:kraus} the two products reduce to \(A_{j,v}A_{i,u}\) and \(A_{i,u}A_{j,v}\) with the same Kraus indices \(u,v\).
This is precisely the two-channel switch, including its off-diagonal control blocks.
Encoding and decoding cannot increase half-diamond distance.
If at most \(m\) calls are made, append unused calls on discarded inputs to bring the counts of \(i\) and \(j\) to \(m\) each.
This at most doubles the budget and puts the simulation in the fixed-count model of Ref.~\cite{cheng}.
Theorems~S2.7 and~S3.4 there give the claims.
Corollary~S2.8 there treats the complete permutation family.

\emph{Upper bound.}
Use one ordinary call for each singleton label.
For each repeated label \(i\), prepare all \(m_i L\) uses of its program together from \(m_iL\) parallel ordinary calls, where \(L\) is a positive integer.
The random dilation superchannel, a circuit transforming parallel channel calls into parallel uses of a common random isometry~\cite{yoshida,girardi}, implements the channel
\[
 \int \mu_i(dV_i)\,(\Ad_{V_i})^{\otimes m_iL}.
\]
Here \(\Ad_{V_i}\) retains the environment, and \(\mu_i\) is obtained by applying a Haar-random unitary on a \(d^2\)-dimensional environment to the environment of a fixed dilation padded to that dimension.
Haar measure is the uniform probability measure invariant under unitary multiplication.
Thus the same dilation is used in every factor of the tensor product.
The conditional isometry construction of Yoshida et al.~\cite[Theorems~3 and~5, Lemma~6]{yoshida} prepares, with maximally mixed target inputs, the state
\begin{equation}\label{sm:eq:program}
 \int \mu_i(dV_i)\int_0^{2\pi}\frac{d\theta}{2\pi}\,
       \bigl(\sigma_{V_i,\theta}^{\otimes L}\bigr)^{\otimes m_i}.
\end{equation}
Each program state is defined by
\[
 \sigma_{V,\theta}=J_{V,\theta}(I_T/d)J_{V,\theta}^\dagger,\qquad
 J_{V,\theta}=\frac{e^{i\theta}\ket0\otimes V_0+\ket1\otimes V}{\sqrt2},
 \qquad V_0\ket\psi=\ket\psi\ket0_E .
\]
The program shares a single phase across all copies for that label. Neither the phase nor the isometry needs to be read out.

The processor in Ref.~\cite[Eq.~(91) and Corollary~S3.10]{cheng} consumes \(L\) copies of \(\sigma_{V,\theta}\) to approximate \(\Ad_V\) with half-diamond error at most \(2\pi^2d^2/L\), retaining the environment.
Conditional on \(V_i,\theta\), the unused groups in~\eqref{sm:eq:program} are in product with all earlier outputs.
The guarantee thus applies at each slot even when its input is entangled with the circuit memory.
Replace the \(b\) calls to repeated labels in the routing circuit of Proposition~\ref{sm:prop:dilation} one at a time.
Contractivity and the triangle inequality bound the total error by \(2\pi^2d^2 b/L\).
The ideal switched channel after tracing the environments is independent of the sampled dilations, so averaging preserves this bound.
Choose \(L=\lceil 2\pi^2d^2 b/\eps\rceil\) if \(b>0\).
If \(b=0\), no programs are needed.
The parallel preparation can precede all singleton calls.
\end{proof}

In particular a shortest word gives \(O(d^2S^2/\eps)\) calls for \(0<\eps<1\).
The construction also works on the control subspaces in Sec.~\ref{sm:app:upper}.
Let \(e=1-q_m\) for adaptation or \(e=1-q_m^2\) for preselection.
When \(e<\eps<1\), a sufficient budget is
\[
 m\left\lceil\frac{2\pi^2 d^2m}{\eps-e}\right\rceil .
\]
After selecting the word, use the construction with error allowance \(\eps-e\).
For preselection, execute the same calls on auxiliary systems if the membership test fails.
In each retained group, interpret routing as the ideal switch on that control subspace. For a fixed Kraus index tuple, the same linear combinations as in Sec.~\ref{sm:app:upper} extract the corresponding ideal Kraus operator with amplitude \(\sqrt{1-e}\). Taking these rows on disjoint index sets gives ideal weight \(1-e\). The replacement error on each outcome is at most its probability times \(\eps-e\), so summing gives the claimed guarantee.

For fixed counts \(N_i\), each pair whose order varies satisfies \(N_i+N_j\ge Q_{\rm sw}(d,\eps)\) without padding.
For \(\Perm_n\) with \(n\ge2\), each call enters \(n-1\) inequalities.
Summing gives \(\sum_iN_i\ge n Q_{\rm sw}(d,\eps)/2\), hence \(\Omega_\eps(nd^2)\) at fixed \(0<\eps<1/2\).
This argument requires the same count vector for every pair.

\subsection{How the cost depends on accuracy}\label{sm:app:accuracy}

\begin{corollary}[Dimension and accuracy]\label{sm:cor:accuracy}
Let \(Q^{\rm ch}_{\cP}(d,\eps)\) be the minimum adaptive budget of ordinary calls at error at most \(\eps\) for a family \(\cP\) containing two distinct orders.
Choose a subsequence of length \(\ell\) common to all the orders and put \(a=n-\ell\).
For \(d\ge2\) and \(0<\eps\le1/4\),
\begin{equation}\label{sm:eq:accuracy}
 \tfrac12 Q_{\rm sw}(d,\eps)
 \ \le\ Q^{\rm ch}_{\cP}(d,\eps)\ \le\
 \ell+a\,\frac{d(d+1)}{2}\left\lceil\pi\sqrt{a/\eps}\right\rceil .
\end{equation}
The upper bound uses a fixed sequence of calls. For \(\Perm_n\), taking \(\ell=1\) gives \(O(n^{3/2}d^2/\sqrt\eps)\) calls.
\end{corollary}

\begin{proof}
The pair restriction in Proposition~\ref{sm:prop:ordinary} preserves the error guarantee and uses \(m\) calls to each channel after padding a budget-\(m\) simulator.
Thus \(Q_{\rm sw}(d,\eps)\le2m\).

\emph{Routing through a common subsequence.}
A common supersequence tells us where to route the target.
A common subsequence tells us which channels we can call directly.
Call its \(\ell\) labels once each, in order.
For every other label prepare a quantum program in advance.
Each branch runs each program once, in the appropriate gap before, between or after the direct calls.

We adapt the sine profile and coherent retrieval construction in Eqs.~(14)--(19) of Ref.~\cite{accuracy}.
We derive the estimate directly from the teleportation matrix.
In deterministic port-based teleportation a sender and receiver share a resource state. The sender measures the input with the sender registers. The measurement outcome selects one of \(N\) receiver registers (ports) as the output, with no correction there.
The entanglement fidelity \(F\) is the probability of passing the projection onto a maximally entangled state after teleporting one half of that state.
For deterministic port-based teleportation with \(N\) ports, the optimal entanglement fidelity is \(d^{-2}\) times the largest eigenvalue of the teleportation matrix~\cite{pbt}.
Its indices are Young diagrams of \(N\) boxes with at most \(d\) rows, that is, partitions of \(N\) into at most \(d\) positive nonincreasing row lengths.
Diagonal entries count removable boxes.
Off-diagonal entries are one for a move of one box and zero otherwise.

Put \(L=\lceil\pi\sqrt{a/\eps}\rceil\).
In the direct sum of these matrices over \(1\le N\le d(d+1)L/2\), use the unit vector supported on row lengths \(\lambda_i=(d-i)L+r_i\), \(1\le r_i\le L\), with entries
\[
 v_\lambda=\prod_{i=1}^d g(r_i),\qquad
 g(r)=\sqrt{\frac{2}{L+1}}\sin\frac{\pi r}{L+1}.
\]
The rows have strictly decreasing positive lengths, so each diagram has \(d\) removable boxes.
Each ordered pair of distinct rows contributes
\((\sum_{r=1}^{L-1}g(r)g(r+1))^2=\cos^2(\pi/(L+1))\) by the sine recurrence.
The Rayleigh quotient therefore gives some \(N\) with fidelity \(F\ge[d+d(d-1)\cos^2(\pi/(L+1))]/d^2\), so \(1-F\le\eps/a\).

Average the teleportation channel by applying a Haar-random unitary to its input and its inverse to all receiver ports. This leaves \(F\) unchanged.
By invariance under \(\overline U\otimes U\), the averaged normalized Choi state has weight \(F\) on the maximally entangled state and is uniform on its orthogonal complement.
Thus the teleportation channel is \(\mathcal T=F\id+(1-F)\mathcal N\) for a channel \(\mathcal N\).
The orbit of the channel under these rotations is compact in finite dimension, so Carath\'eodory's theorem gives a finite ensemble with the same average. Apply \(\mathcal U_i\) to each receiver port of a fresh resource after the inverse rotations, retaining the choice for the later input rotation.
These calls commute with the measurement on the input and sender registers, so selecting the indicated port implements \(\mathcal U_i\circ\mathcal T\).

For each label \(i\), choose a unitary implementation of the known retrieval circuit, retaining the measurement outcome and all unused registers in a dedicated workspace. Control only this known unitary. Each branch invokes it once. Leave the workspace untouched outside that invocation.
Purifying each program with an untouched reference gives the same isometry for \(i\) in every branch.
The direct calls also occupy the same slots on every branch. Expanding in the common environment basis gives~\eqref{sm:eq:kraus} with the \(a\) programmed channels replaced by \(\mathcal U_i\circ\mathcal T\).
Concatenating scaled Kraus lists shows that the switch is affine in each channel.
The ideal switch has weight \(F^a\), giving error at most \(1-F^a\le a(1-F)\le\eps\).
\end{proof}

\smparagraph{The three cyclic orders.}
The orders \(123\) and \(231\) switch channel \(1\) with \(\mathcal U_3\circ\mathcal U_2\).
Each composite call costs two calls. Relabeling gives the same construction for any pair. By the two-channel reduction and this construction, any pair costs between \(Q_{\rm sw}/2\) and \(2Q_{\rm sw}\) at the same error.
For all three, the single boxed call to \(3\) and two programmed gates cost \(O(d^2/\sqrt\eps)\). Write \(R_i\) for retrieval of program \(i\) and read from left to right.
\[
 123\ \longmapsto\ R_1\,R_2\,\boxed{\mathcal U_3}
 \qquad\quad
 231\ \longmapsto\ R_2\,\boxed{\mathcal U_3}\,R_1
 \qquad\quad
 312\ \longmapsto\ \boxed{\mathcal U_3}\,R_1\,R_2 .
\]

\end{document}